\documentclass[10pt,a4paper]{article}
\usepackage{fontspec}
\newfontfamily\medium{Manrope}[Path=fonts/, Extension=.ttf, UprightFont=*-Medium]
\newfontfamily\semibold{Manrope}[Path=fonts/, Extension=.ttf, UprightFont=*-SemiBold]
\newfontfamily\titlefont{Manrope}[Path=fonts/, Extension=.ttf, UprightFont=*-Bold]
\newfontfamily\tnum{Manrope}[Path=fonts/, Extension=.ttf, UprightFont=*-Regular, BoldFont=*-SemiBold, Numbers=Tabular]
\newfontfamily\kickerfont{DMMono}[Path=fonts/, Extension=.ttf, UprightFont=*-Regular, LetterSpace=13]
\usepackage[a4paper,left=27mm,right=27mm,top=23mm,bottom=25mm,footskip=13mm]{geometry}
\usepackage{graphicx}
\usepackage[table]{xcolor}
\usepackage{tabularx,array}
\usepackage{float}
\usepackage{placeins}
\usepackage{etoolbox}
\usepackage{caption}
\usepackage{cite}
\usepackage{enumitem}
\usepackage{listings}
\usepackage{titlesec}
\usepackage{fancyhdr}
\usepackage[most]{tcolorbox}
\usepackage[document]{ragged2e}
\usepackage[colorlinks=true,linkcolor=fg,citecolor=fg,urlcolor=link]{hyperref}
\hypersetup{pdftitle={Bantham: a set of small probabilistic forecasters for engineering time series}, pdfauthor={A. Corbett, T. Dodwell, C. Van den Elsen}}
\definecolor{fg}{HTML}{2B2A27}
\definecolor{muted}{HTML}{6C6961}
\definecolor{rulec}{HTML}{E2DFD6}
\definecolor{panel}{HTML}{F2F0EA}
\definecolor{kicker}{HTML}{3756C9}
\definecolor{accent}{HTML}{0E8577}
\definecolor{accentsoft}{HTML}{E3F1EF}
\definecolor{link}{HTML}{2F4FB3}
\color{fg}
\newcommand{\kickerstyle}{\kickerfont\fontsize{7.2}{10}\selectfont}
\newcommand{\tablesize}{\fontsize{8}{8.4}\selectfont}
\newcommand{\capfont}{\fontsize{8.2}{9.5}\selectfont\color{muted}}
\newcommand{\capb}[1]{\textcolor{fg}{\textbf{#1}}}
\newcommand{\tbh}[1]{\textbf{#1}}
\newcommand{\best}[1]{\textcolor{accent}{\textbf{#1}}}
\newcommand{\grp}[1]{{\kickerfont\fontsize{6.4}{8}\selectfont\color{muted}\MakeUppercase{#1}}}
\newcolumntype{L}[1]{>{\RaggedRight\arraybackslash}p{#1}}
\newcolumntype{Y}{>{\RaggedRight\arraybackslash}X}
\AtBeginEnvironment{table}{\tnum}
\titleformat{\section}{\semibold\fontsize{15.5}{15.5}\selectfont\color{fg}\raggedright}{{\ttfamily\fontsize{8.6}{10}\selectfont\color{muted}\thesection}}{10pt}{}
\titlespacing*{\section}{0pt}{24pt}{3pt}
\titleformat{\subsection}{\semibold\fontsize{11.6}{12}\selectfont\color{fg}\raggedright}{\thesubsection}{6pt}{}
\titlespacing*{\subsection}{0pt}{12pt}{0pt}
\DeclareCaptionFont{capsize}{\fontsize{8.2}{9.5}\selectfont}
\makeatletter\@beginparpenalty=10000 \@itempenalty=10000
\newcommand{\afterfloatbreak}{\ifvmode\if@nobreak\else\penalty\z@\fi\fi}
\AfterEndEnvironment{figure}{\afterfloatbreak}\AfterEndEnvironment{table}{\afterfloatbreak}
\makeatother
\setlist{itemsep=1pt,topsep=0pt,parsep=2pt,leftmargin=1.5em}
\newtcolorbox{summarybox}{enhanced,breakable,colback=panel,colframe=panel,boxrule=0pt,arc=0pt,outer arc=0pt,borderline west={2.4pt}{0pt}{accent},left=13pt,right=12pt,top=9pt,bottom=9pt,fontupper=\fontsize{9.4}{11.7}\selectfont,before skip=14pt,after skip=10pt}
\makeatletter
\renewcommand{\@biblabel}[1]{{\ttfamily\fontsize{7.6}{10}\selectfont\color{muted}#1.}}
\makeatother

\begin{document}
\thispagestyle{fancy}
{\kickerstyle\color{kicker}\MakeUppercase{digiLab · technical report · v0}\par}
\vspace{2pt}
{\titlefont\fontsize{22}{21.2}\selectfont\raggedright Bantham: a set of small probabilistic forecasters for engineering time series\par}
\vspace{4pt}
{\semibold\fontsize{10.4}{13}\selectfont A. Corbett\textsuperscript{1}, T. Dodwell\textsuperscript{1,2} \& C. Van den Elsen\textsuperscript{1}\par}
\vspace{-5pt}
{\medium\fontsize{8.6}{11}\selectfont\color{muted}\textsuperscript{1}digiLab · \textsuperscript{2}University of Bristol\par}
\vspace{1pt}
{\color{rulec}\hrule height 0.5pt}
\vspace{-1pt}
{\ttfamily\fontsize{7.6}{10}\selectfont\color{muted}December 2026\hspace{16pt}v0 release\hspace{16pt}Apache-2.0\par}
\vspace{-1pt}
{\color{rulec}\hrule height 0.5pt}

\begin{summarybox}
{\semibold\fontsize{7.8}{10}\selectfont\color{accent}\addfontfeatures{LetterSpace=8}\MakeUppercase{Summary}}\par\vspace{2pt}
Engineering decisions turn on the probability of the outcome that must not happen. Bantham is a set of small probabilistic forecasters built for that question and trained on engineering and physical data. Version 0 has two members, with 1.2M and 4.7M parameters. Each reads the inputs an operator has planned and returns joint sample paths that respect physical bounds, so the probability of an event, and when it is likely to happen, can be read straight from the forecast. A small learned \emph{guide} steers every forecast at inference. On 48 real engineering test sets, guided Bantham-1.2M is up to 8\% more accurate than a foundation model four times its size, and guided Bantham-4.7M is ahead of one six times its size. Both run on a CPU and are released under Apache-2.0.
\end{summarybox}

\begin{figure}[H]
\includegraphics[width=\textwidth]{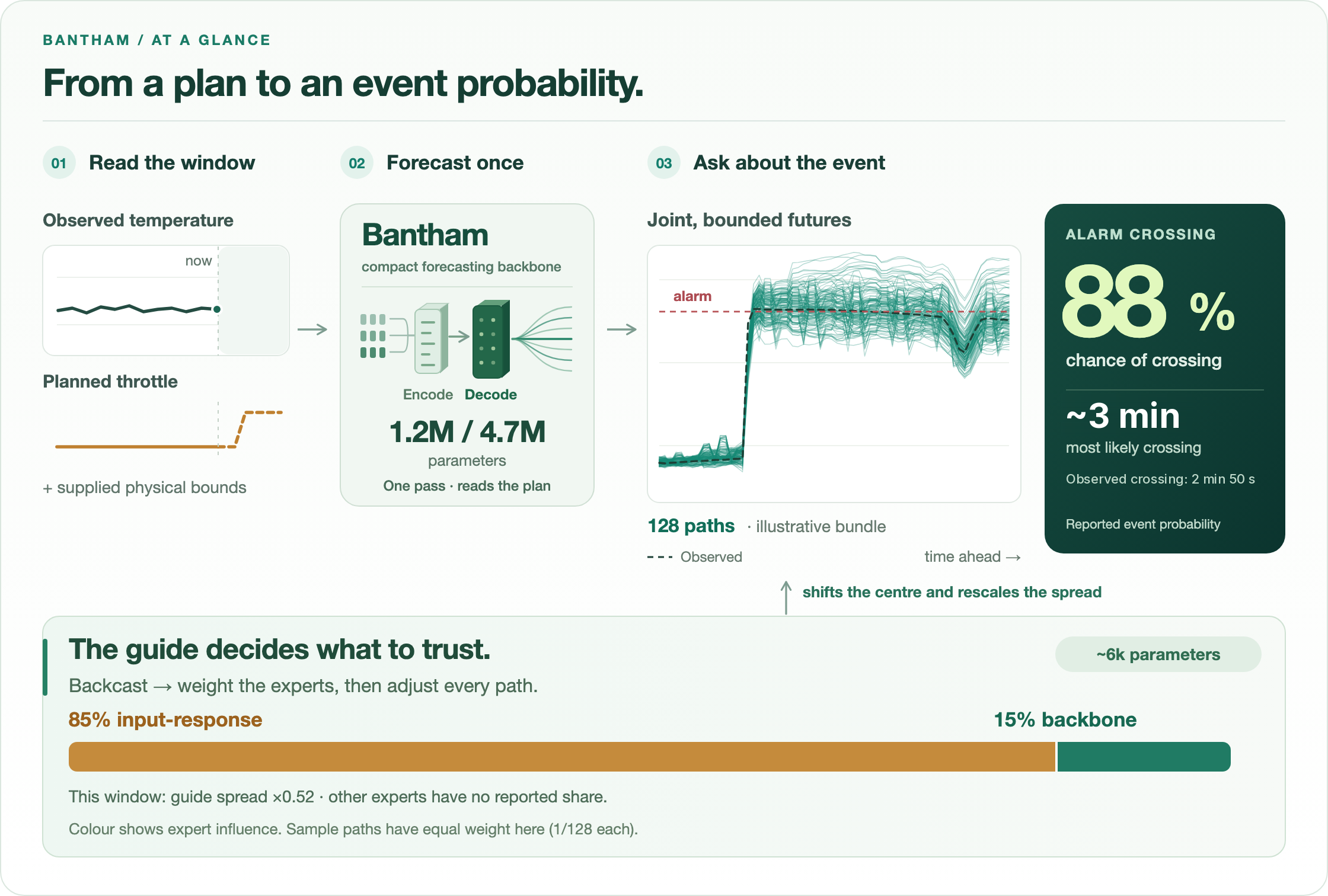}
\caption*{\capb{Bantham at a glance.} The backbone reads a window, the planned inputs and the physical bounds, and returns joint, bounded futures in one pass. A guide of about 6,000 parameters uses a backcast to decide what to trust, then shifts the centre and rescales the spread of every path. The question is answered on the paths: here, the chance that the turbofan of Figure~\ref{fig:1} crosses its alarm threshold, and when.}
\end{figure}

\begin{figure}[t]
\includegraphics[width=\textwidth]{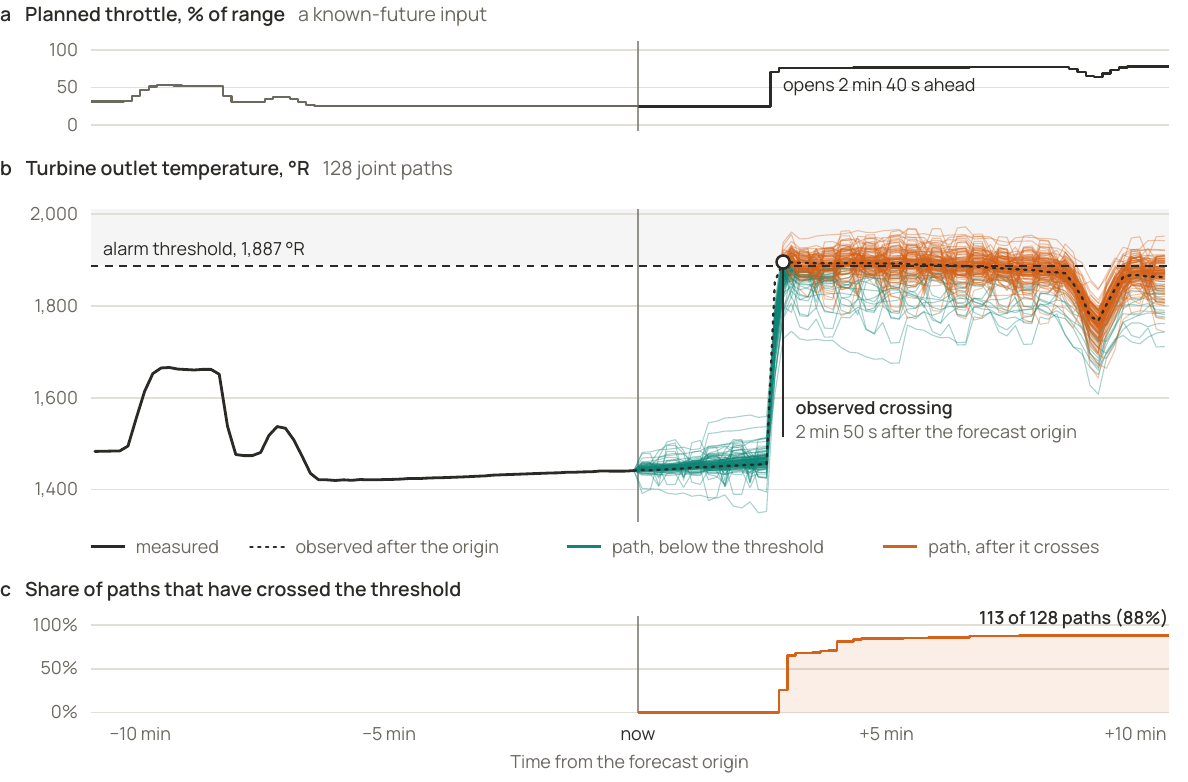}
\caption{\capb{Will it break the alarm threshold, and when?} One held-out window of the N-CMAPSS turbofan~\cite{r9}, forecast by Bantham-1.2M with its guide. Each step is a ten-second mean. \capb{a} The planned throttle, a known-future input. \capb{b} The 128 joint paths of turbine temperature, with what was then observed; a path changes colour where it first crosses the threshold. Nothing in the temperature history announces the rise; the forecast takes it from the plan. \capb{c} The share of paths that have crossed the threshold by each time.}\label{fig:1}
\end{figure}

\section{Why Bantham}\label{sec:1}

Time-series foundation models forecast across datasets without retraining. Trained on large collections of real and synthetic series, they now match or beat tuned statistical baselines on public benchmarks, and each generation has gained from scale and from support for several targets and covariates~\cite{r1,r2,r3,r4,r13}. The benchmarks that drive this progress are dominated by business, web, retail and energy-market series.

Engineering data look different. A machine, a battery or a water network is driven by inputs that an operator sets and often knows in advance. Its signals are bounded by physics: a flow cannot go below zero, and a valve cannot open past fully open. Several channels move together, and they reach the model through sensors that drop out, quantise and drift. A forecaster built for this data should read the plan, respect the bounds and forecast the channels jointly.

The questions are different too. Most forecasting models answer ``what is the most likely value?''. An engineer asks whether the temperature will cross the alarm threshold, and when, or whether the pressure will stay under its limit for the whole manoeuvre. The answer is a probability, and it feeds a decision whose costs are lopsided: a missed exceedance can mean a trip or a damaged asset, a false alarm a stopped machine. A best guess cannot weigh those costs, and an interval that is too narrow is worse than none, because it invites false confidence. The forecast has to be a set of whole possible futures, each physically possible, that together are right about their own uncertainty.

Figure~\ref{fig:1} shows the idea on a turbofan in flight. The flight plan opens the throttle 2~min 40~s ahead. Bantham reads the plan and returns 128 possible futures: 88\% of them cross the alarm threshold, most between 2~min 50~s and 3~min 10~s. The engine crossed at 2~min 50~s.

Bantham is also small on purpose. Engineering forecasts are made where the asset is: on a plant server, at the edge, on sites with no connection to a cloud, and for thousands of signals at once. A model of a few megabytes that runs on a CPU can be deployed there, inspected, and adapted to one asset in minutes. Much of the work behind this report is about getting a model of that size to the accuracy of ones many times larger, and the main tool is the guide: a small learned policy that steers each forecast at inference (Section~\ref{sec:3}).

\begin{table}[t]
\fontsize{6.8}{7.2}\selectfont\setlength{\tabcolsep}{3.2pt}\renewcommand{\arraystretch}{1.55}
\begin{tabularx}{\textwidth}{L{2.55cm}L{2.35cm}YYYYY}
\arrayrulecolor{rulec}\hline
 & \tbh{Bantham} & \tbh{Timestral~\cite{r1}} & \tbh{Chronos-2~\cite{r2}} & \tbh{Toto 2.0~\cite{r13}} & \tbh{TimesFM-2.5~\cite{r3}} & \tbh{TiRex~\cite{r4}} \\ \arrayrulecolor{fg}\hline
Parameters & \best{1.2M and 4.7M} & 5M to 209M & 120M & 4M to 2.5B & 200M & 35M \\ \arrayrulecolor{rulec}\hline
Several targets forecast jointly & \best{yes} & yes & yes & yes & no & no \\ \arrayrulecolor{rulec}\hline
Past-only covariates & \best{yes} & yes & yes & as extra variates & no & no \\ \arrayrulecolor{rulec}\hline
Known-future covariates & \best{yes} & yes & yes & no & external regressor & no \\ \arrayrulecolor{rulec}\hline
Output & \best{joint sample paths and quantiles} & quantiles & quantiles & quantiles & quantiles & quantiles \\ \arrayrulecolor{rulec}\hline
Physical bounds enforced in the model & \best{yes} & no & no & no & no & no \\ \arrayrulecolor{rulec}\hline
Event probabilities and time to threshold & \best{built in, from the paths} & no & no & no & no & no \\ \arrayrulecolor{rulec}\hline
Rare events and extreme quantiles & \best{subset simulation on the paths} & no & no & no & no & no \\ \arrayrulecolor{rulec}\hline
Operator knowledge at inference & \best{maximum-entropy reweighting} & no & no & no & no & no \\ \arrayrulecolor{rulec}\hline
Adaptation without touching the weights & \best{guide, about 6,000 parameters} & no & no & no & no & no \\ \arrayrulecolor{rulec}\hline
Longest context & \best{512} & 32,768 & 8,192 & 4,096 & 16,384 & 2,048 \\ \arrayrulecolor{rulec}\hline
Horizon in one pass & \best{64} & long & 1,024 & about 768 & 1,024 & long \\ \arrayrulecolor{rulec}\hline
Training domain & \best{engineering and physical} & general & general & observability, general & general & general \\ \arrayrulecolor{rulec}\hline
Licence & \best{Apache-2.0} & modified MIT & Apache-2.0 & Apache-2.0 & Apache-2.0 & NXAI community \\ \arrayrulecolor{rulec}\hline
\end{tabularx}
\arrayrulecolor{fg}
\captionsetup{type=table}\caption{Features side by side. Entries for the other models are taken from each model's paper and model card.}\label{tab:1}
\end{table}

This report describes the two members of version 0 and what they do. On 48 test sets of real engineering data, Bantham-1.2M is ahead of a foundation model four times its size, and Bantham-4.7M with its guide is ahead of one six times its size (Section~\ref{sec:5}). Their sample paths stay inside the physical bounds on every set, and the 90\% interval covers about 90\% of outcomes. A worked example on a turbofan shows the questions being asked and checked (Section~\ref{sec:6}), and a few minutes of fine-tuning adapt the small model to sources it has never seen (Section~\ref{sec:7}).

Version 0 is built around five things.

\begin{itemize}
  \item \textbf{Paths, not points.} Every forecast is a set of joint sample paths across several signals, with physical bounds enforced inside the model.
  \item \textbf{Planned inputs.} Setpoints, schedules and flight plans are read as known-future inputs alongside past-only measurements.
  \item \textbf{Questions on the paths.} Event probabilities, time to threshold, rare events and operator knowledge all act on the same object.
  \item \textbf{Guides.} A few thousand parameters steer each forecast at inference, and lift small models most.
  \item \textbf{Small.} 4.8~MB and 18.8~MB of weights. No GPU needed.
\end{itemize}

Table~\ref{tab:1} sets these against the foundation models Bantham is compared with later. The other models are larger, read longer histories and cover more kinds of data; Bantham's differences are in what a forecast is and what can be asked of it.

\section{The model}\label{sec:2}

\begin{figure}[t]
\includegraphics[width=\textwidth]{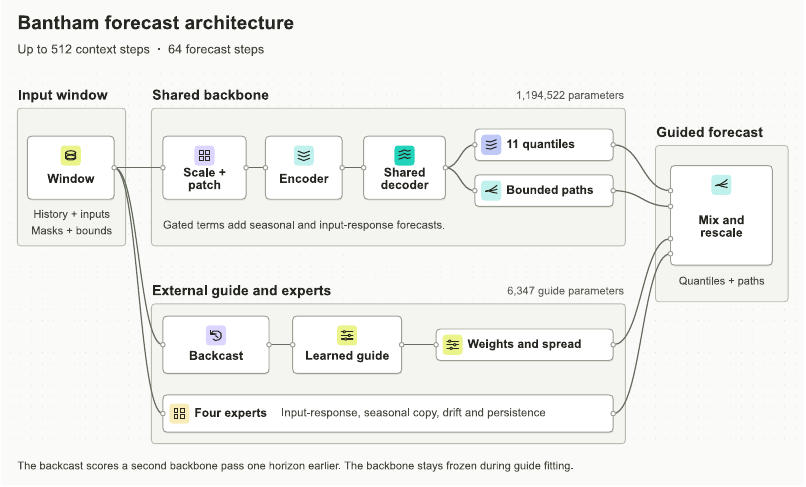}
\caption{\capb{Bantham at forecast time.} The encoder reads the window once. The decoder serves quantiles and sample paths from the same weights. The guide sits outside the frozen backbone.}\label{fig:2}
\end{figure}

A window is a set of channels on one clock: the targets, measurements seen only in the past, and inputs known in advance. Bantham reads up to 512 steps of history and forecasts 64 steps in one pass; longer horizons roll each path forward.

The backbone is a compact transformer with a recursive decoder~\cite{r5}. It has two outputs on the same weights: quantiles, and a path lane that draws whole joint futures, every target at every step, from one draw of noise. Bounds are applied inside the network, in training as well as at inference, so the model learns that a river sits at zero flow or a valve at fully open, instead of having a tail clipped afterwards. Two light structural terms help with what a small network finds hardest: machine cycles that repeat exactly, and responses driven by planned inputs.

\textbf{Training.} Bantham is trained on a broad sweep of engineering problems: measured records from machines, batteries, water, wind, power systems and buildings; physics-based simulators with randomised parameters and inputs; and synthetic series passed through a model of what sensors do to a signal. Together they act as a prior over the kinds of function that physical systems produce. Training is staged, and the 4.7M member is grown from the 1.2M one. Training also draws on a distillation signal from Chronos-2~\cite{r2}, an openly licensed model. Only sources whose licences permit training and the redistribution of weights are used.

\section{Guides}\label{sec:3}

A small model cannot hold everything in its weights, but it can be steered. A guide is a network of about 6,000 parameters that sits outside the frozen backbone and decides, forecast by forecast, how to steer it. It looks at how the backbone and a handful of simple physical strategies would have done on the window's own recent past, then moves the forecast towards what that evidence supports and sets its spread. The backbone's weights are never touched.

\begin{figure}[t]
\includegraphics[width=\textwidth]{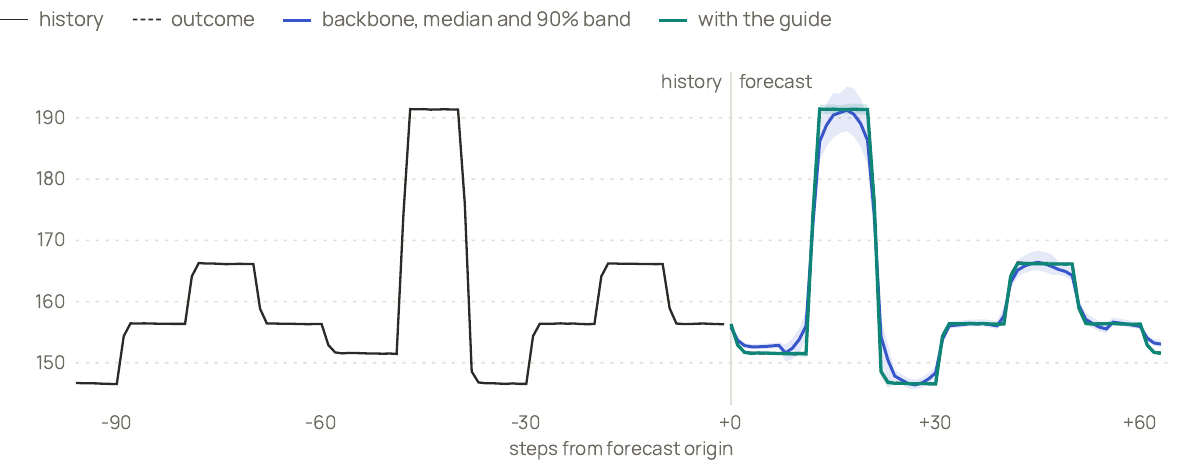}
\caption{\capb{The guide on a hydraulic test rig.}~\cite{r8} (system pressure, bar; a window with the median improvement for this dataset). The backbone follows the shape of the working cycle but blurs its transitions. The guide commits to the evidence of the last cycle and tightens the spread.}\label{fig:3}
\end{figure}

This is a strategic split. Which behaviour to trust on this asset, at this moment, is cheap to decide from evidence and expensive to store in weights. Taking that decision out of the backbone leaves a small network free to spend its capacity on dynamics. Figure~\ref{fig:3} shows it at work on a hydraulic test rig with a 60-step working cycle: the guide sees that the last cycle is the best evidence available, commits to it, and the median error falls from 1.08 to 0.05~bar.

A guide can be used in two ways. The \textbf{pre-trained} guide ships with the model and applies to any series, including datasets it has never seen. A user with past windows of their own asset can \textbf{refit} it in place: only forecasts are needed, no gradients through the model, so it is far lighter than fine-tuning.

\begin{figure}[t]
\includegraphics[width=\textwidth]{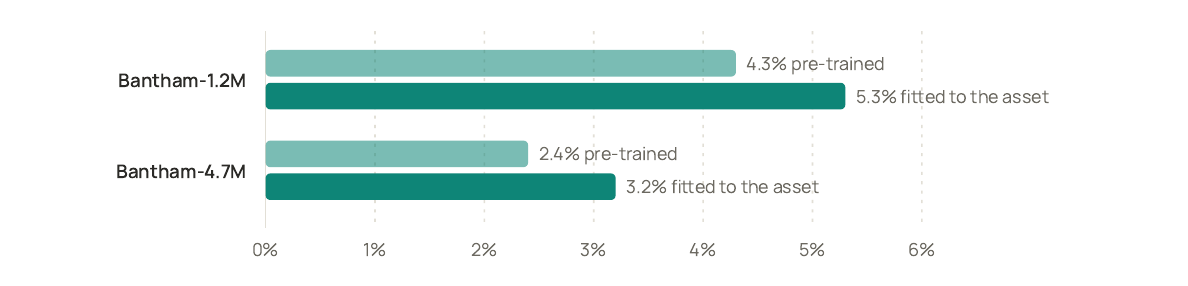}
\caption{\capb{Guides lift small models most.} Improvement in CRPS over the unguided backbone on the 48 real test sets. Pre-trained: each dataset is scored by a guide fitted without it. Fitted: on earlier windows of the same asset, scored on later ones.}\label{fig:4}
\end{figure}

\textbf{Guides lift small models most.} Figure~\ref{fig:4} gives the gain on real engineering data. At 1.2M parameters the guide is worth 4.3\% out of the box and 5.3\% when fitted to the asset; at 4.7M, 2.4\% and 3.2\%. Steering is how a 1.2M model finishes ahead of models many times its size (Section~\ref{sec:5}).

\textbf{Where this leads.} The guides in v0 are trained for forecast accuracy. The same mechanism can be trained towards a goal: the cost of a missed alarm, the reliability of one event probability, a control objective. A frozen backbone with a small, cheap, swappable policy on top is the setting in which optimal and goal-oriented guiding can be studied properly~\cite{r6,r7}, and it is the main line of work that v0 opens.

\section{Asking a question}\label{sec:4}

A Bantham forecast is a weighted set of joint paths, 128 by default. Everything a user asks is computed on those paths.

\begin{lstlisting}
fc  = model.forecast(history, prediction_length=64, past_covariates=sensors,
                     known_covariates=flight_plan, floor=0.0, target_names=["T48", "Nc"])
hot = above("T48", 1887.0)            # a condition, true or false at each step
fc.prob(hot)                          # will the threshold be crossed?   0.88
fc.first_time(hot)                    # when, on each path?              median 3 min
fc.prob_by(hot)                       # crossed by each step?            0.68 by 3 min 30 s
fc.prob(hot.for_at_least(10))         # above for ten steps running?     0.33
\end{lstlisting}
{\capfont The question of Figure~\ref{fig:1} as it is asked with the released package, with the answers for that window. \texttt{above} comes from \texttt{bantham.events}.\par}

\textbf{Events.} The probability of an event is the share of paths on which it holds. Conditions (above, below, between, rising by more than a set amount) combine across channels with and, or and not; a time qualifier says whether the condition must hold anywhere, at a given step, within a window, or for a sustained run. Time to threshold comes from the same paths.

\textbf{What the operator knows.} A site may know its breach rate, or a contracted daily total. Maximum-entropy reweighting~\cite{r10,r11} moves the path weights as little as possible to agree with that knowledge. The paths themselves are untouched, so they stay inside their bounds.

\subsection{Rare events and subset simulation}

The events a safety case cares about are rare, and counting paths cannot reach them. With 128 paths, a 1-in-1,000 event appears on no path in 88\% of forecasts, so the usual answer is zero, exactly where a number is needed. Counting alone needs about 11,000 paths to get within 30\% of the truth.

Bantham can do better because of how its paths are made. Each path is a deterministic function of a vector of Gaussian noise: the same noise always gives the same path. A statement such as ``the peak temperature exceeds the limit'' is therefore a statement about where the noise lands, and the event is a small region of noise space. Its shape is unknown, but the distribution of the noise is known exactly, and any point can be tested by running the model once.

Subset simulation~\cite{r12} finds that region in stages. It writes one tiny probability as a product of larger ones: the chance of passing a first, easy level, then the chance of passing a harder level given the first, and so on up to the limit. If each factor is about one in five, a 1-in-10,000 event is six factors, and each can be estimated well from about a hundred paths. The levels are not chosen in advance; the paths set them as the method runs.

\begin{enumerate}
  \item Draw 128 paths as usual and measure the quantity of interest on each: a peak, a time above a limit, a total.
  \item Set the next level where the top fifth of the paths lie. One path in five passes it, by construction.
  \item Keep the paths that pass and copy them until the population is back to 128.
  \item Nudge the noise behind each copy, rerun the model, and keep the move only if the new path still passes the level. The copies spread out without leaving the region.
  \item Repeat from step 2. Stop when a fifth of the population passes the real limit. The probability is the product of the fractions.
\end{enumerate}

\begin{figure}[t]
\includegraphics[width=\textwidth]{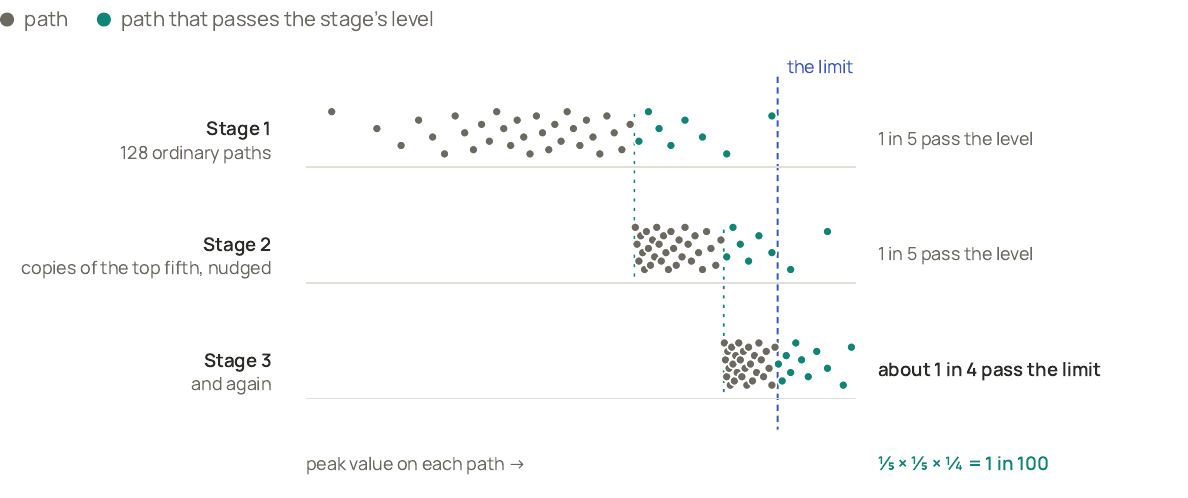}
\caption{\capb{Subset simulation, schematically.} Each dot is one path, placed by the quantity being asked about. Each stage starts from copies of the paths that passed the last level and sets a new level at its own top fifth. The rare-event probability is the product of the stage fractions.}\label{fig:5}
\end{figure}

The nudge in step 4 is what makes this work. It mixes the old noise with a little fresh noise so that the result is still Gaussian, which means the only test needed is whether the new path passes the level. The method never needs the probability density of a path, only the ability to run the model on chosen noise, and it uses nothing beyond the model itself: no extra training and no temperature.

The cost is counted in decoder passes, since the window is encoded once. A 1-in-10,000 event takes five levels and about 2,000 passes. Plain counting with 2,000 paths returns zero four times in five; subset simulation returns a number every time. The populations of the successive levels also give extreme quantiles, such as the 1-in-1,000 peak. In a pilot on an early 1.2M model, subset simulation halved the error of rare-event probabilities at equal cost and never returned zero, where counting did on 43\% of windows at the rarest level. It is a tool for the tail: for events that are not rare, counting is already as good.

\section{Results}\label{sec:5}

We score every model on identical windows of 48 test sets of real engineering data: turbomachinery and process plant, batteries, water, wind, power systems and buildings. Test windows come from later periods or from units the model has not seen. Accuracy is CRPS relative to Timestral-5M~\cite{r1}, the strongest model of comparable size, averaged geometrically over the sets.

\subsection{Accuracy for size}

\begin{figure}[t]
\includegraphics[width=\textwidth]{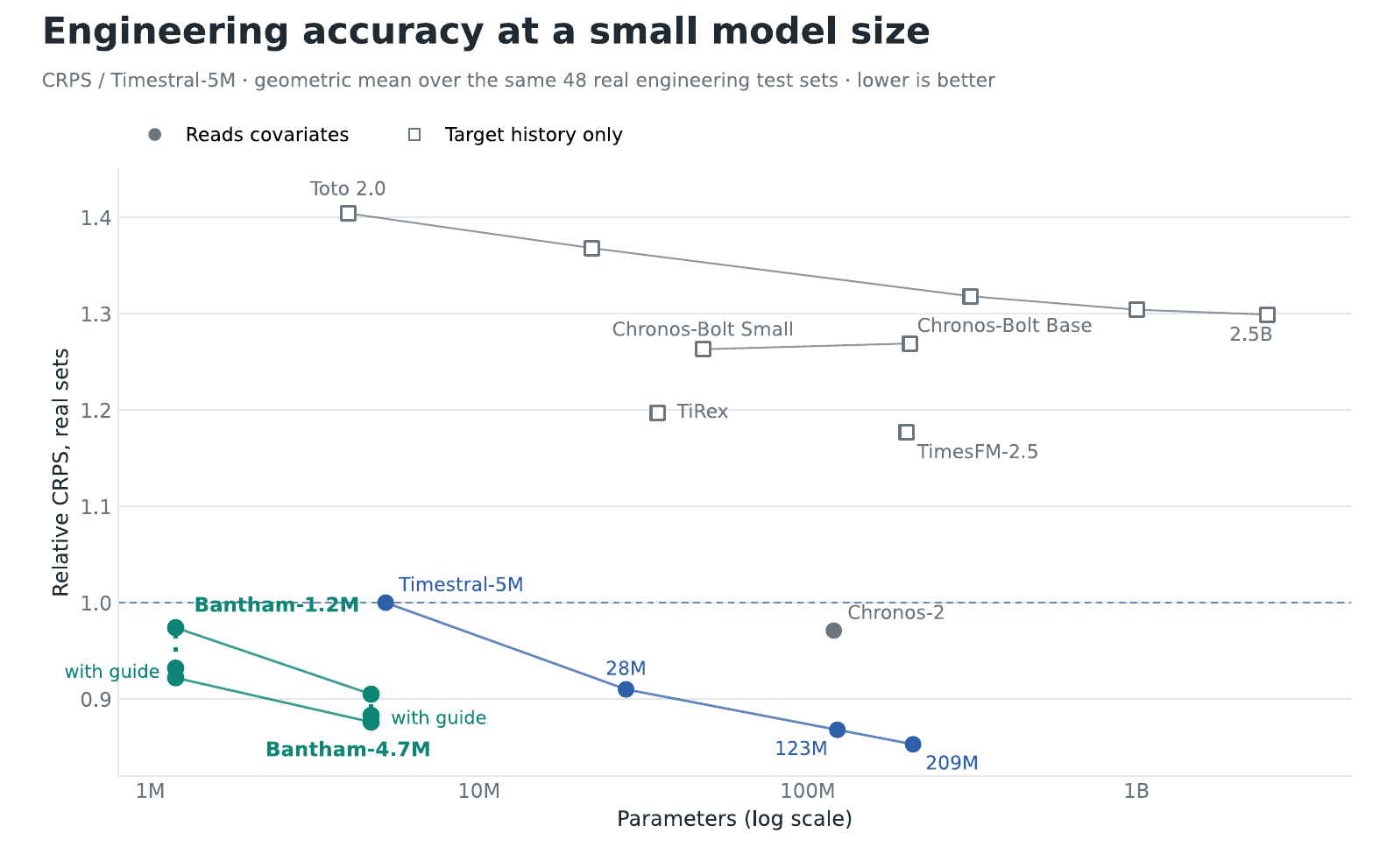}
\caption{\capb{Accuracy against size on real engineering data.} CRPS relative to Timestral-5M on the same 48 test sets; lower is better. Filled circles read the covariates, open squares forecast from the target's own history. Teal points are Bantham: at each size the backbone on top and its guide below.}\label{fig:6}
\end{figure}

\begin{table}[t]
\tablesize\renewcommand{\arraystretch}{1.55}
\begin{tabularx}{\textwidth}{Yrr}
\arrayrulecolor{rulec}\hline
\tbh{Model} & \tbh{Parameters} & \tbh{CRPS, 48 real sets} \\ \arrayrulecolor{fg}\hline
\rowcolor{accentsoft}Bantham-1.2M & 1.2M & ×0.974 \\ \arrayrulecolor{rulec}\hline
\rowcolor{accentsoft}Bantham-1.2M with guide & 1.2M & ×0.932 to ×0.922 \\ \arrayrulecolor{rulec}\hline
\rowcolor{accentsoft}Bantham-4.7M & 4.7M & ×0.905 \\ \arrayrulecolor{rulec}\hline
\rowcolor{accentsoft}Bantham-4.7M with guide & 4.7M & ×0.883 to ×0.876 \\ \arrayrulecolor{rulec}\hline
Timestral-5M~\cite{r1} & 5.2M & ×1.000 \\ \arrayrulecolor{rulec}\hline
Timestral-28M & 28M & ×0.910 \\ \arrayrulecolor{rulec}\hline
Chronos-2~\cite{r2} & 120M & ×0.971 \\ \arrayrulecolor{rulec}\hline
Timestral-123M & 123M & ×0.868 \\ \arrayrulecolor{rulec}\hline
Timestral-209M & 209M & ×0.853 \\ \arrayrulecolor{rulec}\hline
\multicolumn{3}{l}{\rule{0pt}{14pt}\grp{Forecasting from the target's own history}} \\ \arrayrulecolor{fg}\hline
TiRex~\cite{r4} & 35M & ×1.197 \\ \arrayrulecolor{rulec}\hline
TimesFM-2.5~\cite{r3} & 200M & ×1.177 \\ \arrayrulecolor{rulec}\hline
Toto 2.0~\cite{r13} & 2.5B & ×1.299 \\ \arrayrulecolor{rulec}\hline
\end{tabularx}
\arrayrulecolor{fg}
\captionsetup{type=table}\caption{CRPS relative to Timestral-5M on identical windows, geometric mean over the 48 sets; lower is better. Guide range: pre-trained on other datasets, to fitted on the asset. Single runs.}\label{tab:2}
\end{table}

Bantham-1.2M is ahead of the 5M reference with no guide, and 8\% ahead with one. Bantham-4.7M with no guide is just ahead of a 28M model; with its guide it comes within 1\% of one of 123M. Reading the inputs matters: every model that forecasts from the target's own history is well behind on this data, at any size.

\begin{figure}[t]
\includegraphics[width=\textwidth]{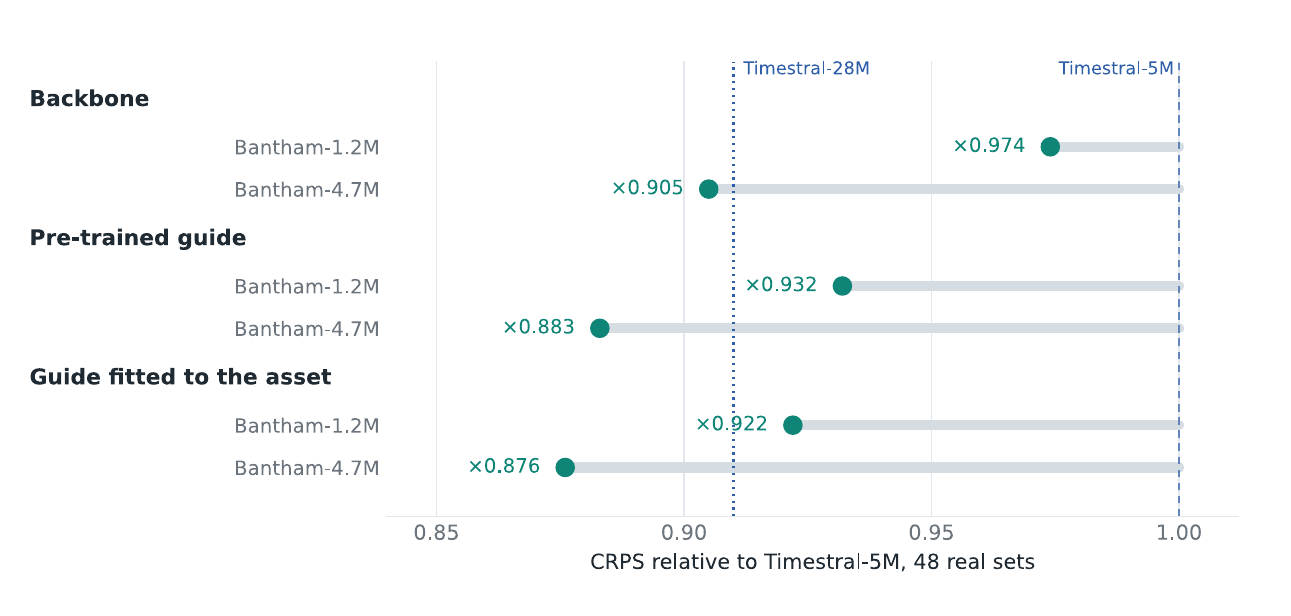}
\caption{\capb{What the guide adds.} Each member as a backbone, with its pre-trained guide on datasets the guide has not seen, and with a guide fitted to the asset. Dotted line: Timestral-28M.}\label{fig:7}
\end{figure}

\begin{figure}[t]
\includegraphics[width=\textwidth]{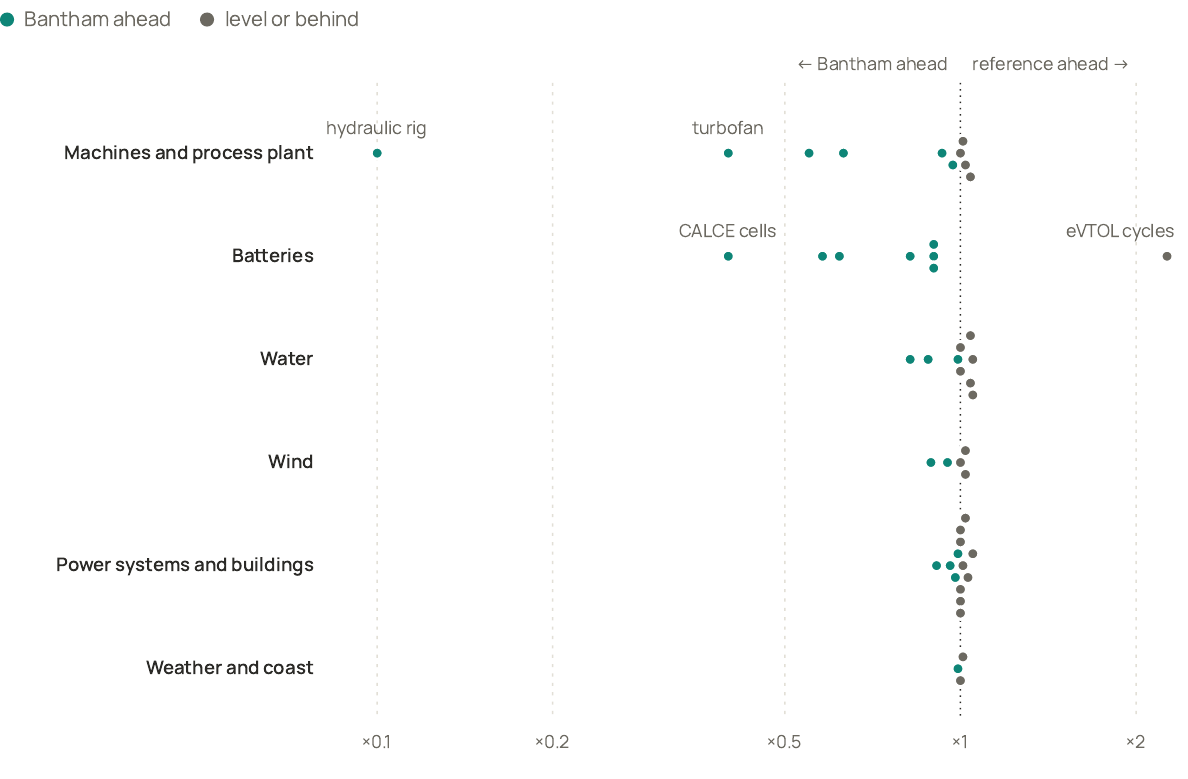}
\caption{\capb{Set by set.} CRPS of guided Bantham-4.7M relative to Timestral-5M on each of the 48 real test sets (log scale; left of the dotted line is better). The largest gains are on systems that are driven by inputs or that repeat.}\label{fig:8}
\end{figure}

Bantham is strongest on machines and batteries, where signals are driven by inputs or repeat, and level with the reference on grid, water and weather series, which reward long seasonal memory.

\subsection{Paths you can use}

\begin{figure}[t]
\includegraphics[width=\textwidth]{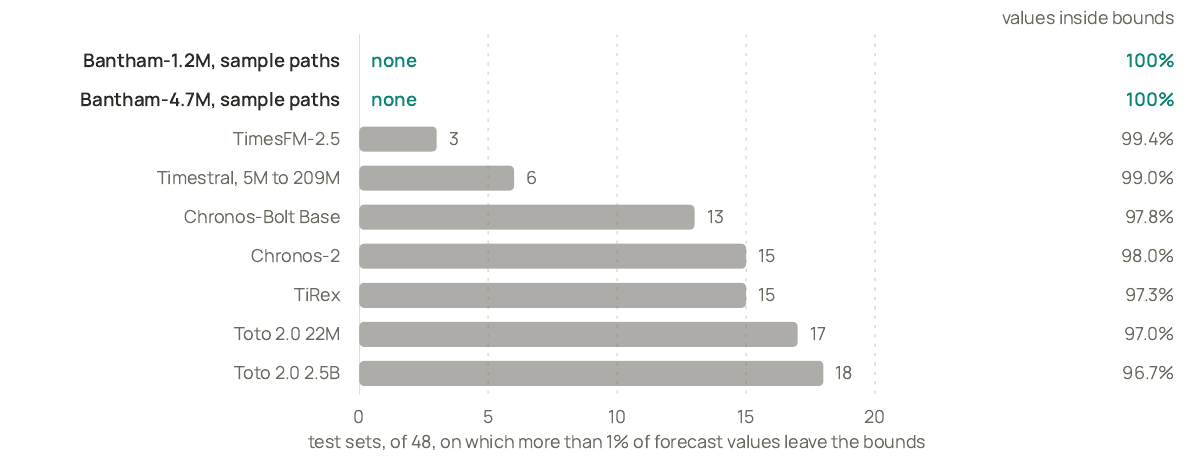}
\caption{\capb{Forecasts that are physically possible.} How often each model forecasts values outside the floor or ceiling that the data source supplies, on the 48 real test sets. Bantham rows are its sample paths.}\label{fig:9}
\end{figure}

\textbf{Possible.} On all 48 sets, 100\% of the values on the backbone's sample paths are inside their physical bounds. Every other model in Figure~\ref{fig:9} leaves them on between 3 and 18 sets.

\textbf{Joined up.} On the variogram score, which measures how well values hang together across steps and channels, Bantham-4.7M's paths are the best of any model compared, ahead of a 209M model (×0.754 against ×0.800). Bantham-1.2M's (×0.824) are ahead of a 28M model.

\textbf{Calibrated.} The 90\% interval of the paths covers a median of 90.4\% of outcomes for Bantham-4.7M and 90.8\% for Bantham-1.2M, and lies between 85\% and 95\% on 43 and 41 of the 48 sets.

\subsection{Footprint}

Bantham is small enough to run next to the asset. The weights are 4.8~MB for Bantham-1.2M and 18.8~MB for Bantham-4.7M, and the guides add about 50~kB. The PyTorch weights load in under a tenth of a second on a CPU; an ONNX graph takes a few seconds, once per process. Table~\ref{tab:3} gives the case that matters on a plant server or an edge box: one forecast for one asset, on a CPU.

\begin{table}[t]
\tablesize\renewcommand{\arraystretch}{1.55}
\begin{tabularx}{\textwidth}{Yrrrr}
\arrayrulecolor{rulec}\hline
\tbh{One guided 64-step forecast, one series} & \tbh{Paths} & \tbh{1 thread} & \tbh{4 threads} & \tbh{8 threads} \\ \arrayrulecolor{fg}\hline
\rowcolor{accentsoft}Bantham-1.2M, single signal & 32 & 0.15~s & 0.15~s & 0.14~s \\ \arrayrulecolor{rulec}\hline
\rowcolor{accentsoft}Bantham-1.2M, ten-channel window & 32 & 0.85~s & 0.51~s & 0.37~s \\ \arrayrulecolor{rulec}\hline
\rowcolor{accentsoft}Bantham-1.2M, ten-channel window & 128 & 2.9~s & 1.5~s & 1.1~s \\ \arrayrulecolor{rulec}\hline
Bantham-4.7M, single signal & 32 & 0.25~s & 0.20~s & 0.19~s \\ \arrayrulecolor{rulec}\hline
Bantham-4.7M, ten-channel window & 32 & 1.9~s & 0.96~s & 0.69~s \\ \arrayrulecolor{rulec}\hline
Bantham-4.7M, ten-channel window & 128 & 7.1~s & 3.4~s & 2.3~s \\ \arrayrulecolor{rulec}\hline
\end{tabularx}
\arrayrulecolor{fg}
\captionsetup{type=table}\caption{Time for one forecast of one series on a CPU, with the pre-trained guides. Single signal: one target and no covariates. Ten-channel window: two targets, four known-future and six past-only inputs. 512 steps of history; median of five calls after two warm-ups; PyTorch, 32-bit, on an AMD EPYC 9554.}\label{tab:3}
\end{table}

\textbf{One asset.} A guided forecast of a single signal takes about 0.15~s on one CPU thread. A ten-channel window with 32 joint paths takes under a second on one thread and 0.37~s on eight. The cost follows the two things the user chooses, the number of channels and the number of paths, and the guide accounts for half of it or more: without the guide, the single-signal forecast takes 34~ms and the ten-channel one 0.18~s on eight threads.

\textbf{One file, any runtime.} Each member also ships as a single ONNX graph with its guide inside (6.5~MB and 20.2~MB), so a guided forecast needs no PyTorch and no extra code around the model. In ONNX Runtime on one CPU thread, the graph returns a guided single-signal forecast with 32 paths in 55~ms for Bantham-1.2M and 118~ms for Bantham-4.7M, and a nine-channel window in 0.21~s and 0.56~s: roughly two to four times faster than the PyTorch figures in Table~\ref{tab:3}. The graphs reproduce the PyTorch model to within a few ten-thousandths of the window's own spread.

\textbf{Memory.} A forecasting process peaks at about 0.7~GB for Bantham-1.2M and under 1~GB for Bantham-4.7M. Roughly 0.5~GB of that is the PyTorch runtime; the model and a forecast account for the rest.

\textbf{A fleet.} Forecasts batch well. On eight CPU threads in batches of 16, a guided ten-channel forecast with 32 paths costs 0.30~s per series for Bantham-1.2M and 0.63~s for Bantham-4.7M. On one GPU it costs 8~ms and 12~ms per series, more than 7,000 series a minute for the smaller member. GPU memory grows with the batch and the number of paths: one series at 128 paths needs under 0.5~GB, a batch of 64 needs 16~GB for Bantham-1.2M and 32~GB for Bantham-4.7M. For one asset at a time a GPU adds little (0.30~s against 0.37~s on eight CPU threads), because the guide's share of the work does not speed up on it.

\textbf{Adapting.} The fine-tuning of Section~\ref{sec:7} takes 4 to 7 minutes on one GPU. Without a GPU it is still practical for the smaller member: the same recipe runs at 6.6~s a step on eight CPU threads, which comes to about three hours, and to about six hours for Bantham-4.7M (timed per step and scaled to the full recipe).

\section{A worked example: a turbofan in flight}\label{sec:6}

N-CMAPSS~\cite{r9} is NASA's run-to-failure dataset of turbofan engines flown through recorded flight profiles. We forecast turbine outlet temperature and core speed jointly from 512 steps of history, with the flight plan as known-future input. Each step is a ten-second mean, so a window holds 85 minutes of flight and a forecast runs 10~min 40~s ahead. The question is the one in Figure~\ref{fig:1}.

\begin{table}[t]
\tablesize\renewcommand{\arraystretch}{1.55}
\begin{tabularx}{\textwidth}{YL{4.3cm}l}
\arrayrulecolor{rulec}\hline
\tbh{Question} & \tbh{Forecast} & \tbh{Observed} \\ \arrayrulecolor{fg}\hline
Will the temperature cross the threshold within the forecast? & 0.88 (113 of 128 paths) & crossed \\ \arrayrulecolor{rulec}\hline
When, on paths that cross? & median 3~min & 2~min 50~s \\ \arrayrulecolor{rulec}\hline
Crossed by 2~min 30~s / 3~min 30~s / 5~min? & 0.00 / 0.68 / 0.84 & -- \\ \arrayrulecolor{rulec}\hline
\end{tabularx}
\arrayrulecolor{fg}
\captionsetup{type=table}\caption{Answers read from the 128 joint paths of Figure~\ref{fig:1}.}\label{tab:4}
\end{table}

\begin{figure}[t]
\includegraphics[width=0.85\textwidth]{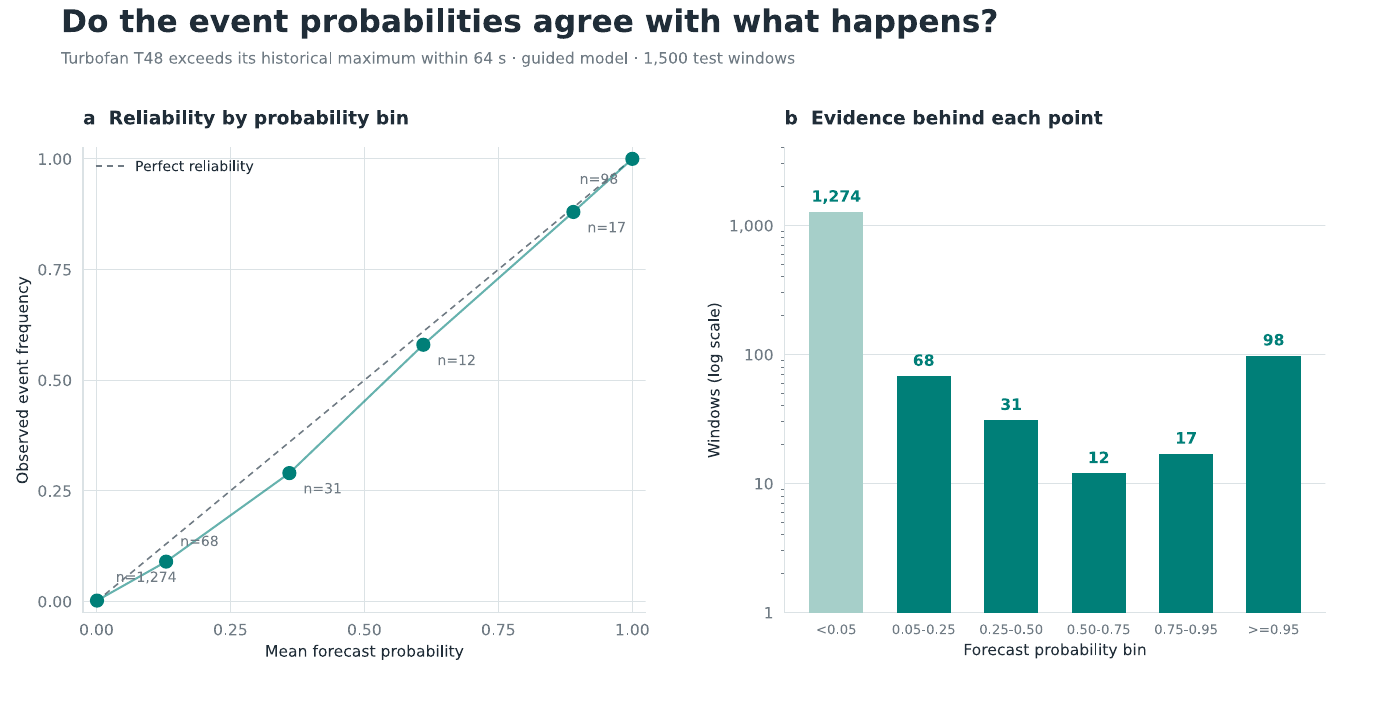}
\caption{\capb{Do the event probabilities agree with what happens?} \capb{a} Observed frequency against forecast probability on 1,500 turbofan test windows; the dashed line is perfect reliability. \capb{b} The number of windows behind each point.}\label{fig:10}
\end{figure}

One window proves nothing, so we asked the same kind of question on 1,500 test windows: does the temperature rise above the highest value in its history within the horizon? Bantham's probabilities have a Brier skill of 84\% over the base rate and are reliable across the range (Figure~\ref{fig:10}). Where the event happened and was forecast, the median error in the time of crossing was one step, or ten seconds.

\section{Fine-tuning on your own asset}\label{sec:7}

Guides adapt Bantham without touching its weights. When an operator has more data from an asset, the backbone itself can be fine-tuned, and at this size that takes minutes.

We took three sources that are not in Bantham's training data and that it finds hard out of the box: light-aircraft flight records, drive cycles of a lithium-ion cell, and a Kaplan hydro turbine. Bantham-1.2M was fine-tuned on each source's own training data with one fixed recipe of 1,500 steps and no tuning per dataset, then scored once on held-out flights, test runs and periods.

\begin{figure}[t]
\includegraphics[width=\textwidth]{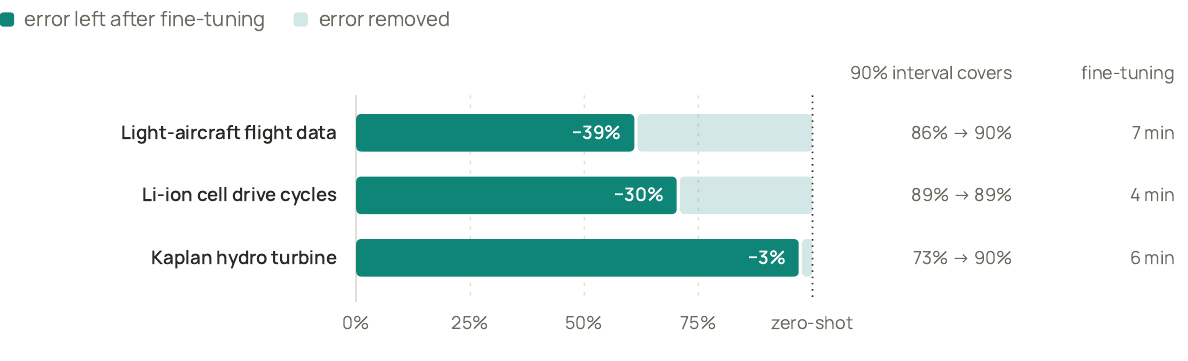}
\caption{\capb{Minutes of fine-tuning, Bantham-1.2M.} CRPS of the sample paths after fine-tuning as a share of the same model's zero-shot CRPS; shorter is better. Right: share of outcomes inside the 90\% interval of the paths before and after, and training time on one GPU. Test windows are held out from fine-tuning.}\label{fig:11}
\end{figure}

On flight data, the hardest of the three, fine-tuning removes 39\% of the forecast error and brings the 90\% interval from 86\% coverage to 90\%. On the battery cell it removes 30\%. On the turbine the accuracy gain is small, but the 90\% interval goes from covering 73\% of outcomes to 90\%. Each run took between 4 and 7 minutes on one GPU.

\begin{figure}[t]
\includegraphics[width=\textwidth]{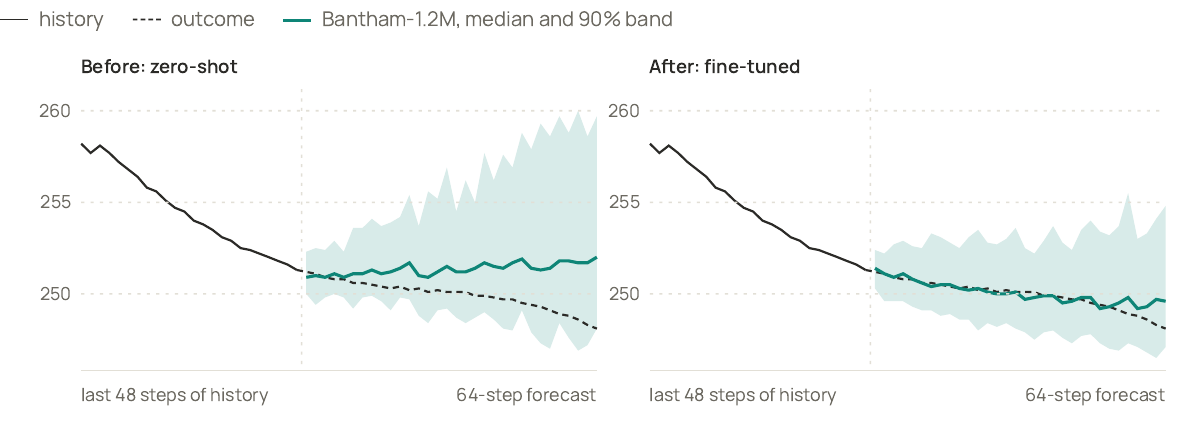}
\caption{\capb{One flight, before and after.} Cylinder-head temperature (°F) on a held-out flight; the test window with the median improvement. Zero-shot, the forecast levels off and its band drifts upward. After fine-tuning it follows the cool-down, with a tighter band.}\label{fig:12}
\end{figure}

\section{Scope and availability}\label{sec:8}

\textbf{Scope.} Bantham is not designed as a general-purpose forecaster. Its training is a prior over the functions that physical systems produce, so series with no physical process behind them, such as retail sales or web traffic, are not well represented. For that kind of data, use a general-purpose model. For driven, bounded, multichannel physical systems, Bantham is built for the job.

\textbf{Availability.} The v0 weights, their guides and the inference package are released under Apache-2.0. The package loads both members through one interface: a forecast call that takes the history, the planned inputs and the bounds, and returns joint sample paths and quantiles. The code is at \href{https://github.com/digiLab-ai/bantham}{github.com/digiLab-ai/bantham}, the weights at \href{https://huggingface.co/digiLab-ai}{huggingface.co/digiLab-ai} and the documentation at \href{https://digilab-ai.github.io/bantham/}{digilab-ai.github.io/bantham}; the package installs with \texttt{pip install bantham}.

\section{What comes next}\label{sec:9}

Version 0 is a starting point, and the next release builds on it in three directions.

The first is data. More engineering sources are going into training, among them district heating, borehole fields, compute clusters, electric vehicles and bridges, and a second benchmark of real sources that no model has seen is frozen and will be scored like the first. The aim is a model that is as strong on a kind of plant it has never met as it is today on the kinds it knows.

The second is guides. In v0 they are trained for forecast accuracy. Next they will be trained towards a goal: the cost of a missed alarm, the reliability of one event probability, a control objective. This is the research line we expect to matter most, because it turns a forecaster into something that can be pointed at a decision.

The third is adaptation. Guide fitting and fine-tuning will ship as utilities in the package, so that the examples of Sections~\ref{sec:3} and~\ref{sec:7} are one call each. Further members will join the set on the same architecture and interface.

\end{document}